# Revisiting special quasirandom structures and small sets of ordered structures

Gus L. W. Hart[1] and David Reith[2]

[1]Department of Physics and Astronomy, Brigham Young University, Provo, Utah 84602, USA
[2]Materials Design SARL, 92120 Montrouge, France

Special quasirandom structures (SQSs) model a random alloy with one small ordered cell. Small sets of ordered structures (SSOSs) model it with a few cells, each with a weight. Both are usually chosen by matching cluster correlations, because computing the energies of many candidate cells with density functional theory (DFT) has been too expensive. Universal machine-learned interatomic potentials (uMLIPs) now agree with DFT about as closely as two DFT databases agree with each other, and they are much cheaper. With two uMLIPs we computed the energies of about 70,000 ordered cells for each of 164 binary alloys and 1,100 alloys of three to five species (nearly 90 million cells in all), and fitted a cluster expansion to each alloy. We choose each SQS by its error in the energy over many alloys on the same lattice. For an alloy not used in the choice, a small SQS chosen this way has a typical error of 0.02 to 0.13 standard deviations of the alloy’s formation energies, at compositions from $x = 1/8$ to $7/8$. It is at least as accurate as an SQS of the same size chosen by any of the correlation-based criteria we tried. Equal weights on a suitable set of correlation shells do as well on FCC and BCC, but the right set is not known in advance, and on HCP every set we tried is worse. For three to five species an SSOS is usually more accurate than one SQS, at a higher cost. We provide a library of recommended SQSs and SSOSs, with the error to expect for an untested alloy.

# I. Introduction

## A. Special quasirandom structures

Engineered materials are often solid solutions, so predicting the properties of a random alloy is a common task. Can one determine those properties with a single DFT calculation? The naive answer is “yes, compute them in a large, randomly decorated supercell of $N$ atoms.” But random-supercell estimates converge slowly. The statistical error falls as $1/\sqrt{N}$, and there is a systematic bias that falls as $1/N$. The alternative proposed in [1] is to *design* a small ordered cell that mimics the random alloy, the so-called special quasirandom structure (SQS).

In the language of a binary cluster expansion [2–7] based on an Ising model, each site carries a variable $s = \pm 1$ that says which of the two species occupies it. The *correlation* $\Pi_{k,m}(S)$ of a structure $S$ is the product of the $s$’s on the sites of a $k$-site cluster $m$, averaged over every copy of that cluster in $S$. In a binary random alloy at concentration $x$ the sites are independent, so the ensemble-averaged correlation is $\langle \Pi_k \rangle = (2x - 1)^k$. So at $x = 1/2$ every correlation with $k > 0$ vanishes. An SQS is a structure $S$ whose most important correlations match these averages. The error an SQS calculation makes in a property $P$ is a sum over clusters,

$$\langle P \rangle - P(S) = \sum\nolimits^{2+} D_{k,m} \left[ (2x - 1)^k - \Pi_{k,m}(S) \right] J_{k,m},$$

where $\langle P \rangle$ is the value of $P$ in the random alloy, $J_{k,m}$ is the cluster's coefficient in the expansion of $P$ (for the energy, the effective cluster interaction), $D_{k,m}$ is the number of copies of the cluster per site, and the 2+ means the sum skips the $k = 0$ and $k = 1$ terms (the empty and on-site terms).

The first SQS, an eight-atom [113] superlattice, makes the first- and second-neighbor pair correlations vanish at $x = 1/2$ [1]. Truncating the sum to the shortest pairs assumes that interactions decay with distance and that pair interactions dominate, a compromise forced by the cost of DFT in the early 1990s. Larger SQSs match more pair correlations and the first triplets. Jiang et al. tabulated 16-atom bcc cells for reuse on any bcc binary [8], Shin et al. did the same for hcp [9], and ATAT's `mcsqs` automated the search for any lattice and composition [10]. A ternary has more correlations to match than a binary, and the published ternary cells [11, 12] have 32 to 36 atoms, compared with 16 for binaries. Whether matching more correlations requires a larger cell has not been established.

## B. Small sets of ordered structures

Jiang and Uberuaga argued that the SQS construction becomes less practical as the number of components increases, and proposed replacing a large SQS by a *small set of ordered structures* (SSOS) [13]. Its structures are small cells from an enumeration of all distinct cells [6, 14], chosen so that their weighted correlations together match those of the random alloy. In analogy to Gaussian quadrature, a property of the random alloy is approximated by a weighted sum over the structures, $f_R \approx \sum_i w_i f(S_i)$, with positive weights that sum to one. The idea came out of their work on disorder in oxides [15]. For inverse II–III spinel oxides and equiatomic quinary bcc alloys, an SSOS reached the accuracy of large supercells at lower cost than an SQS of similar quality [13]. Later work extended the method to other compositions and averaged several sets, tens of small cells in all [16–19].

## C. What they are used for, and what is still open

Both SQS and SSOS rely on two assumptions. The first is that a few short two- and three-body clusters describe the energy of an alloy well enough. The second is that structures chosen to reproduce the energy of the random alloy also reproduce its other properties. SQSs have been used for electronic structure [20–22], nitrides [23, 24], CALPHAD databases [9] and oxides [15, 25], almost always with two species on one sublattice. Most of the DFT work on multicomponent alloys collected in Ref. [26] is on properties other than the energy, such as magnetism, elasticity, local lattice distortions, short-range order, phonons and defects. Each of these properties can be expanded in the same correlations as the energy, with its own coefficients [2], but whether the same clusters matter for them is not known. Cells that are equally good by the usual criteria give different elastic constants for $\mathrm{Ti}_{0.5}\mathrm{Al}_{0.5}\mathrm{N}$, and roughly 100 atoms are needed [24, 27].

For the random alloy, several questions are still open. The oldest is which correlations a cell should match, and with what weights. Common practice is to match the first few pair and triplet shells with equal weights. The user chooses how many shells, and in some codes also the weights [10, 28]. Equal weights are the natural choice when the coefficients $J_{k,m}$ of the energy are not known, as was the case when SQSs were introduced.

Is there a universal SQS, or a universal SSOS, for each lattice, one that serves every chemistry on it, or does each alloy need its own? The answer depends on whether only the choice of clusters matters, or also the values of their coefficients, which differ from one alloy to the next. The question can now be tested, because the energies of tens of thousands of structures can be computed for many chemistries, and cluster expansions fitted to them give the coefficients.

Three more questions concern the size of the cell, the properties it is used for, and the benchmark. When a small SQS falls short, for example away from the equiatomic composition or with five components, is a larger one needed? Does an SQS chosen for the energy also serve the other properties in the list above? And is the cluster-expansion random-alloy energy, used as the benchmark, itself trustworthy? Other recent work asks whether the relevant state is random at all [29, 30], builds random cells of hundreds of thousands of atoms [31] or fits cluster expansions of quinary alloys directly [32]. We do not take up non-random states here.

The purpose of this paper is to show that, with energies for many chemistries in hand, an SQS can be chosen by weighting each correlation by its effect on the energy, and that the SQS chosen this way is at least as good, on every lattice, as one of the same size chosen by any rule we tried that is based on correlations alone. It builds directly on the SQS method and on the cells and tools developed for it. We test SQS and SSOS across many chemistries against a reliable reference, and we test each SQS on alloys whose energies were not used to choose it. The other questions above are answered along the way.

# II. The test bed

Answering these questions empirically requires realistic energies for thousands of structures in hundreds of chemistries. Our *training set* is the set of cells whose energies we computed and to which we fitted each chemistry’s cluster expansion. It contains about 70,000 ordered cells per chemistry, of up to 16 atoms (32 on HCP, whose primitive cell has two atoms), nearly 90 million in all. The binaries alone would require more than ten million DFT calculations. With universal machine-learned interatomic potentials (uMLIPs) we can now compute such data fairly cheaply.

The best uMLIPs are reliable surrogates for DFT. In a recent benchmark [33] we showed that three large DFT databases disagree with one another. For the same metallic structure, the median difference in formation energy is 5.8 meV/atom between AFLOW and Alexandria and 8.4 meV/atom between AFLOW and OQMD. The best uMLIP, once its elemental reference energies are matched to AFLOW’s, agrees with AFLOW as closely as Alexandria does.

We compute every energy in this paper with eSEN [34], one of the most accurate uMLIPs (Appendix D). In a few alloys the energies vary from one cell to another by less than eSEN differs from a second potential, GRACE-2L [35]. We leave these alloys out, because in most of them every reasonable cell has nearly the energy of the random alloy, so we learn little about SQSs from them (Appendix B).

A uMLIP is only a surrogate for DFT, so we computed with DFT the energies of 55 of the cells compared in Sec. IV, in nine binaries, three on each lattice with large, intermediate and small spreads of formation energy (Appendix E). For 53 of the 55 cells, DFT and eSEN give the energy relative to the random alloy to within 5 meV/atom, and for the other two to within 10 meV/atom. Where eSEN finds a large difference between two cells, DFT finds it too.

We computed the training sets with eSEN for 45 FCC, 28 BCC and 91 HCP binaries and for 1,100 alloys of three to five species (Appendix L). Each energy is computed with the atoms held on the ideal lattice sites and only the volume relaxed, so no cell can relax into a different crystal structure. Our test is therefore of an SQS on the ideal lattice, where the cluster expansion and the correlations of an SQS are defined. We also relaxed the atoms and the cell completely in six FCC binaries (Appendix G). In three of them (Ag–Ni, Al–Pd and Al–Ni) this changes the energies of the cells relative to one another by more than the two potentials disagree, so there the best SQS on the ideal lattice need not be the best one after relaxation.

The magnitude of formation energies differs widely between chemistries. *Compound formers*, such as Al–Ni, are alloys in which the lowest formation energy of any cell is below $-100$ meV/atom. In alloys such as Ag–Au the formation energies are small and change little from one configuration of the atoms to another. An error of 5 meV/atom is therefore small in Al–Ni and large in Ag–Au, so we divide a candidate SQS's error in the energy by $\sigma_E$, the standard deviation of the formation energies of all the chemistry's cells (89 meV/atom for Al–Ni and 7.5 meV/atom for Ag–Au).

# III. The energy of the random alloy

The primary test compares the energy of an ordered cell with the energy of the random alloy, $\langle E \rangle$. We take $\langle E \rangle$ from the cluster expansion by setting every correlation to its random-alloy value $(2x - 1)^k$. The expansion is fitted to cells of at most 16 atoms, so this is an extrapolation to an infinite cell. Before we judge any candidate SQS against $\langle E \rangle$, we check the extrapolation directly, using large cells whose sites are occupied at random.

One may think that 128-atom cells would be large enough. For six FCC binaries we generated random cells of 32, 64, 128, 256 and 1,024 atoms with concentrations $x = 1/4$, $1/2$ and $3/4$ and computed their energies with eSEN (Appendix H). Figure 1 shows the energies at $x = 1/2$.

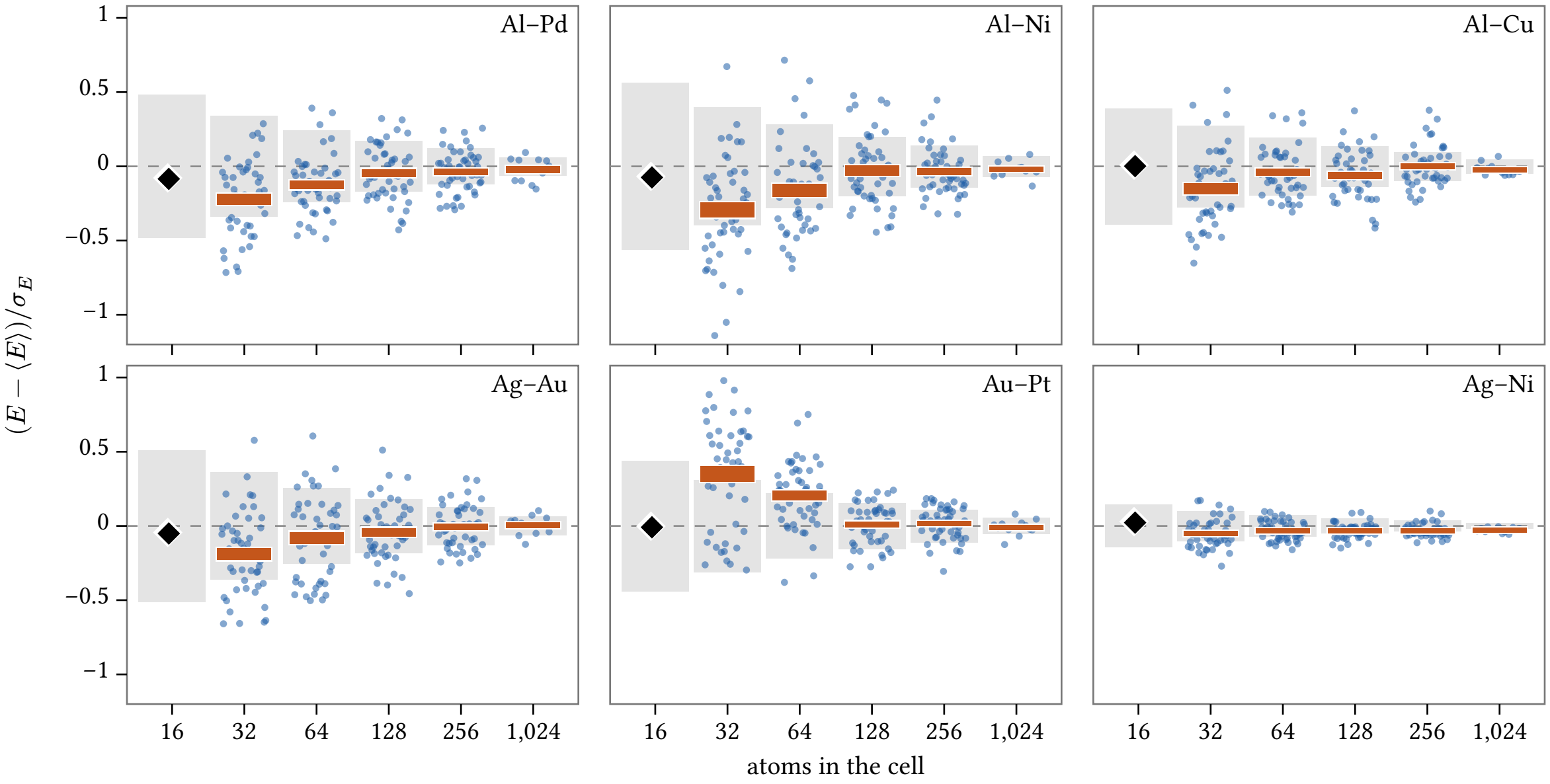

FIG. 1. Energies of random FCC cells at $x = 1/2$ relative to the random-alloy energy $\langle E \rangle$ of the cluster expansion (dashed line), in units of $\sigma_E$. Dots: single cells, 48 at each size up to 256 atoms and 12 at 1,024, spread sideways so that they do not overlap. Orange boxes: the mean, plus and minus one standard error (a thin line where that is smaller). Gray bars: $\pm c/\sqrt{N}$, with $c$ fitted to the scatter of the chemistry's single cells and continued to 16 atoms, where we computed no random cells. Black diamond: the 16-atom SQS of Sec. IV, chosen with that chemistry left out, at its eSEN energy.

The means differ from $\langle E \rangle$ in part because each cell holds exactly $xN$ atoms of one kind. That makes unlike neighbors slightly more common than in the random alloy and lowers every pair correlation by $4x(1 - x)/(N - 1)$. The energy of the cell drops below $\langle E \rangle$ where the pair interactions favor unlike neighbors, as in most of the compound formers, and rises where they favor like neighbors. Appendix H derives the shift and compares it with the difference in each of the six alloys.

The energies of large random cells confirm $\langle E \rangle$, although the expansion that gives it was fitted only to cells of at most 16 atoms. The scatter between random cells and the difference between their mean and $\langle E \rangle$ both shrink as the cell grows, and the difference decreases roughly as $1/N$. With 1,024-atom cells every mean lies within $0.07\sigma_E$ of $\langle E \rangle$ (2.6 meV/atom or less), for all six chemistries at all three compositions.

The random cells show the slow convergence of random supercells. The standard deviation of the energies of single random cells falls only as $1/\sqrt{N}$ (Appendix H, Fig. 7). A single 16-atom SQS (chosen by its energy, Sec. IV) lies a median $0.03\sigma_E$ from $\langle E \rangle$, about five times closer than a random cell of 128 atoms, and about as close as a random cell of 1,024 atoms. The SQS method is clearly superior to a brute-force approach.

The cluster expansion is less accurate for cells outside its training set. On several hundred such cells per lattice its prediction misses the eSEN energy by up to $0.18\sigma_E$ (root mean square), compared with at most $0.03\sigma_E$ on the training cells (Appendix I). We attribute the error to long-range strain energy, because it grows with the difference in size of the two elements and is two to four times larger in elongated cells than in compact ones (Appendix I). The expansion carries this energy only for the cell shapes it was fitted to. We therefore score every candidate SQS by its eSEN energy, not by the expansion’s prediction of it.

# IV. Selecting an SQS based on its energy error

We now turn to the main question of this paper. Which correlations should an SQS match, and how should they be weighted? Equal weights on enough of the first few shells are expected to give a good SQS. A natural extension weights each correlation by its coefficient in the cluster expansion of the energy, so that a mismatch counts by how much it changes the energy. We call these *energy weights*.

Two candidates are equivalent if their energy errors, root mean square over the chemistries of a lattice, differ by less than the resolution, which for binaries is $0.07\sigma_E$ on FCC and $0.05\sigma_E$ on BCC and HCP. Above this difference eSEN and GRACE-2L order 90% of pairs of good candidates the same way.

## A. Matching the shortest clusters with equal weights

Equal weights can do well, but the right list depends on the lattice. We applied four lists of shells, from the first two pair shells to ten pair and four triplet shells, to the roughly 11,000 candidate cells of the training set at $x = 1/2$ on each lattice, and scored the cell each list chooses by its energy error (Fig. 2). On FCC the list of ten pair and four triplet shells chooses the same cell as energy weights. On BCC the list of six pair and two triplet shells gives a cell equivalent to ours, and the longer list a cell with about eight times the error. On HCP the cell from every list we tried is worse than ours. The correlations alone do not show which list is right.

Why do equal weights fail? With a short list of shells, many cells match all the listed correlations exactly, and we have no way to choose among them by their correlations. On BCC 356 candidates match the first two pair shells exactly, with energy errors from 0.04 to $0.34\sigma_E$, and the best BCC candidate is among them. The same happens among 8-atom cells of Ni–Pt [36]. With a long list no cell matches every shell, and equal weights treat every mismatch as equally important.

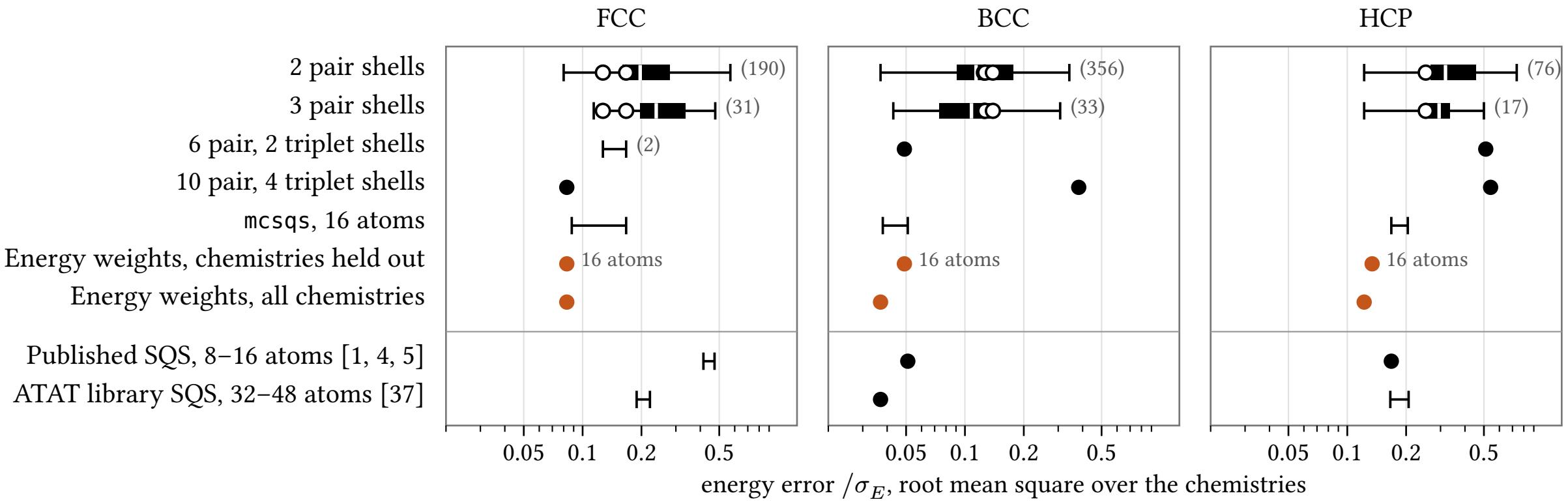

FIG. 2. Energy errors at $x = 1/2$ of the cells chosen by each method, in units of $\sigma_E$, root mean square over 43 FCC, 22 BCC and 75 HCP binaries and both namings of each. Lower is better, and the horizontal axis is logarithmic. Cells above the thin rule have at most 16 atoms (32 on HCP). A row labeled by shells shows the candidate whose listed correlations, weighted equally, are closest to $(2x - 1)^k$. On HCP each list has one more pair, because the nearest neighbors in and between the close-packed planes differ. Where several candidates match the listed shells exactly (their number in parentheses), the bar spans all of them, the box the middle half with a white tick at the median, and the open dot the candidate chosen when ties are broken by the next shells (two stay tied on FCC and three on BCC). `mcsqs`: ATAT’s search with the inputs of its library cells, limited to 16 atoms (bar: eight runs). Orange: the candidate chosen by energy weights, with its held-out error (Sec. IV) in the last orange row. Below the rule are the SQSs of Refs. [1] (FCC, 8 atoms), [8] (BCC, 16) and [9] (HCP, 16) and ATAT’s library cells [37] (32, 48 and 32 atoms). There a bar spans the two ways of assigning the species to the sites, and a dot means both give the same score. With energy weights the held-out error is below $0.1\sigma_E$ on FCC and BCC and about $0.13\sigma_E$ on HCP.

## B. Weighting each correlation by its coefficient

The energy error of an SQS arises from the sum of the individual cluster contributions, with each correlation deviation weighted by its corresponding cluster expansion coefficient. For a chemistry $c$ with coefficients $J^c_{k,m}$ and standard deviation $\sigma_E$, the normalized energy error of a cell $S$ is

$$e_c(S) = \frac{1}{\sigma_E} \sum\nolimits^{2+} D_{k,m} \left[ \Pi_{k,m}(S) - (2x - 1)^k \right] J^c_{k,m}.$$

This sum shows how much each correlation contributes to the error. To score a cell we use its eSEN energy $E(S)$ instead, $e_c(S) = [E(S) - \langle E \rangle]/\sigma_E$, because the expansion is less accurate for cells outside its training set (Sec. III).

Choosing a cell for one chemistry is easy, and says little about the others. For any single chemistry at least one of the roughly 11,000 candidates at $x = 1/2$ has $|e_c|$ below 0.001, because only one number, the random-alloy energy, needs to be matched.

Instead, we select the candidate structure that minimizes the root-mean-square value of $e_c$ across all chemistries associated with a given lattice. The SQS should not depend on which species is called A and which is B. At $x = 1/2$ we therefore choose only among cells that are their own species exchange, which stay the same when the two species are switched. The SQS at $1 - x$ is the SQS at $x$ with its species exchanged.

To test the choice on chemistries not used to make it, we use leave-one-out cross-validation. For each chemistry, we repeat the choice on the remaining chemistries and evaluate the energy error of the chosen cell for the chemistry left out. We call the root mean square of these errors over the chemistries the *held-out error*. It is the error to expect for a new alloy. Earlier SQSs were chosen by their correlations alone and checked in one to a dozen alloys, against a cluster expansion, a larger cell or experiment [1, 8, 9, 13, 20–22, 36, 38]. Such checks show how a cell does in those alloys but not what error to expect in a new one.

One small SQS serves every chemistry of a lattice. At $x = 1/2$ its held-out error is equivalent to its error over the alloys it was chosen on (Fig. 2), and the choice is stable (Appendix J). The energy weights also remove the choice of how many shells to list. Every cluster in the expansion is included, with weights as defined by the chemistry.

## C. Choosing an SQS in practice

Our binary SQS at each composition is the training-set candidate with the smallest root mean square of $e_c$ over the chemistries of its lattice. On HCP away from $x = 1/2$ the training set holds few cells of 24 and 32 atoms, so there we also screened arrangements on those cells (Appendix I). The SQSs found this way have 32 atoms. At every composition the error for each left-out alloy is less than half of that alloy’s $\sigma_E$ (Table I).

Figure 3 compares our SQSs with cells from ATAT. The cells that `mcsqs` [10] finds at 16 atoms are equivalent to our 16-atom SQSs on FCC and BCC. On HCP ours are better except at $x = 1/2$, even when limited to the same number of atoms.

A larger cell is not always a better one. At $x = 1/2$ the FCC cell in ATAT’s SQS library [37] has twice as many atoms as our SQS and more than twice the error, most of it from a few alloys (Appendix K). Away from $x = 1/2$ a larger cell can help. There the library cells are better than our 16-atom SQSs at most compositions on FCC, and equivalent or worse on HCP. The training set holds no FCC cell of more than 16 atoms, so we also screened arrangements on FCC cells of 32 atoms (Appendix I). At 32 atoms our FCC SQSs are equivalent to the library cells away from $x = 1/2$ and better at $x = 1/2$ (Fig. 3). At $x = 1/8$ and $3/8$ they are also better than our 16-atom SQSs by more than the resolution, so there we recommend them (Table I). On BCC our 16-atom SQSs are already equivalent to ATAT’s 32- and 48-atom cells at every composition, so we did not search larger cells there.

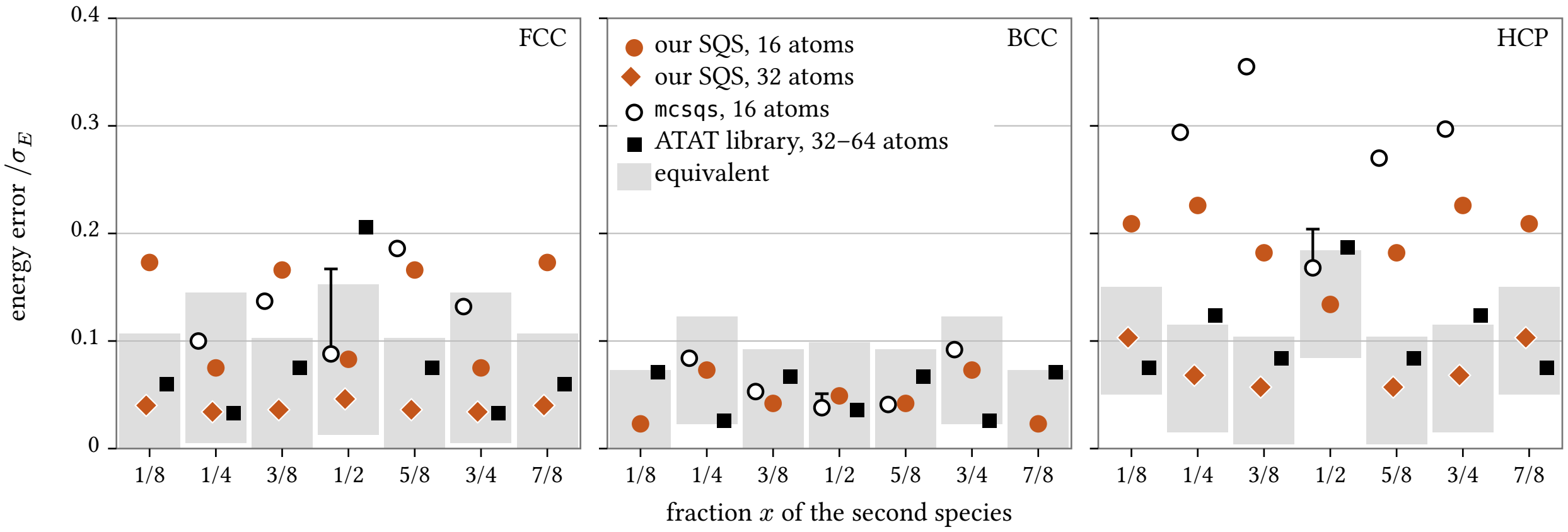

FIG. 3. Energy error of our SQSs and of ATAT’s cells, root mean square over 43 FCC, 22 BCC and 75 HCP binaries. Lower is better. Cells in a gray bar are equivalent to our SQS of Table I, which is scored by its held-out error. Orange circles and diamonds: our best cells of 16 and 32 atoms. Our SQS of Table I has 32 atoms on HCP away from $x = 1/2$ and on FCC at $x = 1/8$, $3/8$, $5/8$ and $7/8$, and 16 atoms elsewhere. The FCC cells of 32 atoms lie outside the training set (Appendix I). The open black circles are the best of eight `mcsqs` runs, with a line to the worst, which on FCC is the result of seven of the eight. We made no runs at $x = 1/8$ and $7/8$. The squares are the cells of ATAT’s library [37]. Our advantage is clearest on HCP, and on BCC all the cells are equivalent.

# V. SQSs and small sets of ordered structures for multicomponents

The next question is whether small SQSs retain their accuracy over every chemistry as the number of species increases, or whether larger cells are required. We repeat the tests of Sec. IV at the equiatomic composition for alloys of three, four and five species on each lattice, choosing the SQS with the smallest root mean square of $e_c$ and assessing it by its held-out error (Fig. 4). The training sets contain few equiatomic configurations, so we generated 28,000 to 91,000 equiatomic candidate configurations on the cells of the training set for each lattice and number of species (Appendix L). We computed the energies of every candidate that could compete, in every assignment of the species, and chose the cell on those energies, so the choice does not rest on the expansion (Appendix L). The resolution is $0.025\sigma_E$ for the ternaries and $0.03\sigma_E$ for four and five species (Appendix B).

An SQS that meets a target $e_c$ still leaves the user with an arbitrary choice. Exchanging the species of an equiatomic cell generally gives a different structure with a different energy [39, 40]. Even a binary SQS that is not its own species exchange must be computed both ways and the energies averaged, and with $k$ species there are $k!$ ways to assign the species to the sites. We remove this choice with an assignment rule. The elements of an alloy are sorted by Mendeleev number [41] and assigned to the site labels A, B, C, and so on in that order, so each alloy has only one structure. We choose the cell with the smallest error over every assignment of the species. We then choose the assignment with the smallest error under the rule and use it for every alloy. For four and five species the rule lowers the error of one SQS or leaves it equivalent (Appendix M).

Small SQSs remain accurate as the number of species increases. From three to five species the error of one SQS does not increase by more than the resolution on any lattice (orange dots in Fig. 4). As for the binaries, it is largest on HCP. We also tested larger cells. Compared over every assignment of the species, ATAT’s 36-atom ternary cell [37] and the best of 400 random 20-atom quinary cells are equivalent to our SQSs within our resolution, and both cost more (Appendix P). For alloys of three to five species a small SQS is therefore sufficient, provided that enough configurations are sampled.

Replacing one SQS by an SSOS can improve the accuracy further. The estimate of $\langle E \rangle$ is then the weighted sum of the energies of the structures $S_i$, and its error is $\sum_i w_i e_c(S_i)$. For each number of structures up to five, we choose the structures and weights that minimize the root mean square of this error over the chemistries (Appendix Q). Because the weights are fitted to the energies, we call these sets *energy-fitted*. Jiang and Uberuaga chose theirs to match the correlations of the random alloy [13]. The species of each structure are assigned by Mendeleev number, as for an SQS, and we assess each SSOS by its held-out error.

Figure 4 shows this error against the cost of each SSOS (Appendix P). In earlier studies an SSOS was cheaper than an SQS because it was compared with SQSs of 64 to 125 atoms [13, 16–19]. The structures of our SSOSs have 10 to 16 atoms (up to 32 on HCP), as many as our SQSs, so each added structure costs about as much as another SQS, and the gain of an SSOS here is in accuracy, not cost.

For FCC and BCC binaries no SSOS improves on one SQS by more than the resolution. HCP is different. There an SSOS of three structures has a third of the SQS’s error, at about twice the cost. On HCP even an SSOS of five structures chosen to match the correlations, without any energies, is better than one SQS, and it is the best choice we found when no energies are available (Appendix Q).

For three species an SSOS of four structures is more accurate than one SQS on every lattice, and so it is for four and five species on FCC and HCP (blue lines in Fig. 4). It has about half the error of one SQS or less, at 3 to 5 times the cost. For the BCC quaternaries and quinaries the two are equivalent. No SSOS of training-set structures is both cheaper than one SQS and more accurate by more than the resolution. Jiang and Uberuaga’s quinary SSOSs [13] each have three five-atom structures, chosen to match the correlations of the random alloy. They cost about 70% of our quinary SQS and are at least as accurate (Appendix P).

The structures of an SSOS can also be shared among several compositions, with only the weights changed [17]. For our ternaries a shared set is as accurate as one SQS at each of four compositions at 0.7 times the cost when its structures have at most 8 atoms. Otherwise it is no cheaper than a separate SQS or SSOS of similar accuracy (Appendix N).

An SSOS is more accurate than one SQS because the errors of its structures can cancel. A correlation that is too large in one structure can be offset where it is too small in another, so errors in the energy cancel between structures as well as within each one. Table I therefore lists an SSOS beside the SQS for three to five species and for HCP binaries at $x = 1/2$.

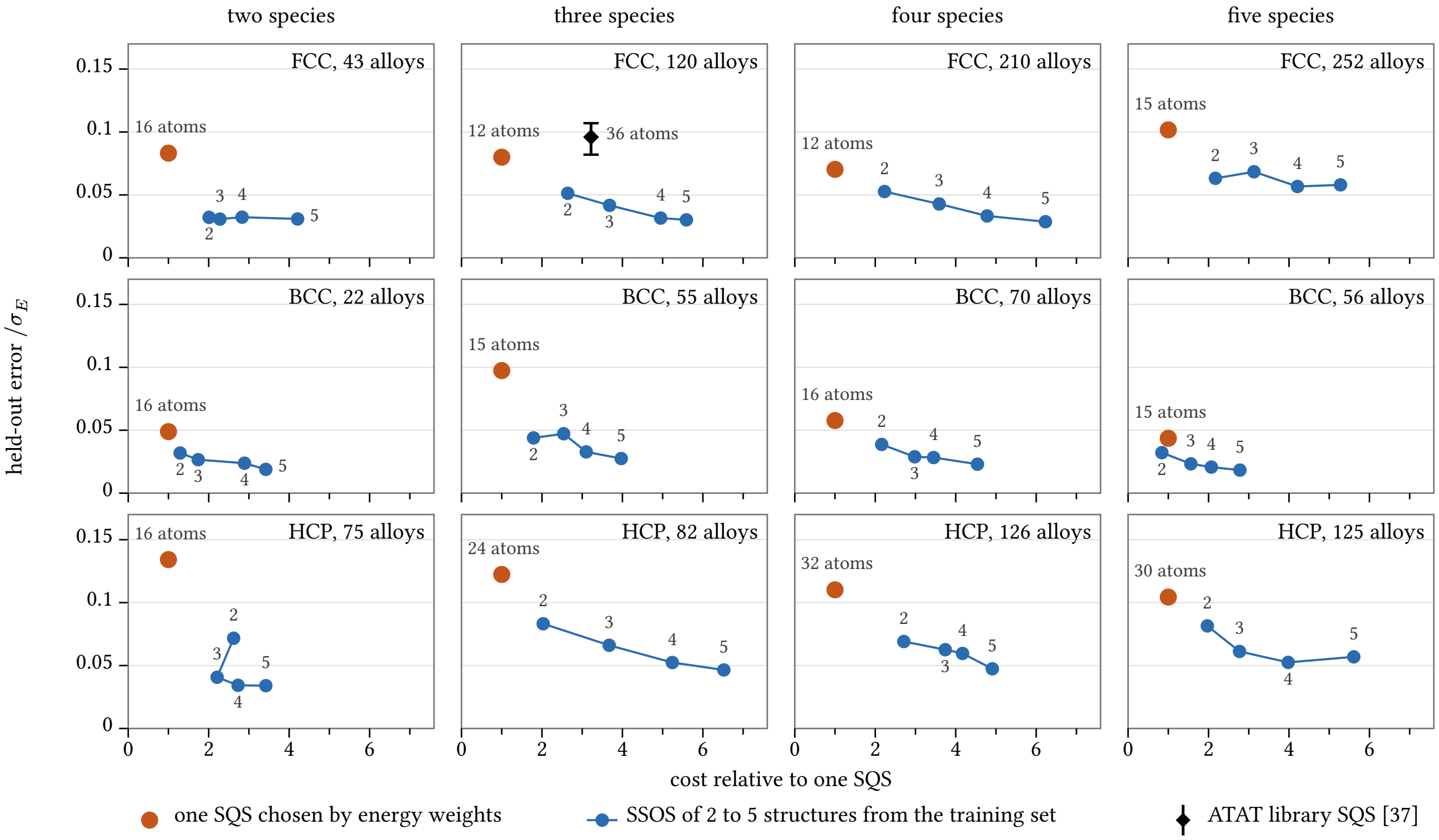

FIG. 4. Held-out error against cost for FCC, BCC and HCP alloys (rows) of two to five species (columns) at the equiatomic composition. The error is in units of $\sigma_E$, root mean square over the alloys (and both namings of a binary), each scored by a choice made on the others, with the elements of three to five species assigned to the sites by Mendeleev number. The cost is that of a plane-wave calculation relative to the one SQS of the panel (Appendix P). Orange dot: one SQS chosen by energy weights, labeled with its number of atoms. Blue line: an energy-fitted SSOS of two to five training-set structures, labeled with their number. The binary SQSs, and every structure of the binary SSOSs, are their own species exchange (Sec. IV). Black: ATAT’s 36-atom ternary library cell [37], with a bar spanning its errors for the separate assignments of the species and a diamond for its error over all of them. ATAT’s binary cells are in Fig. 3.

# VI. Beyond energies

SQSs are used mainly to predict properties of the random alloy other than its energy, such as its volume, bulk modulus, elastic constants, local lattice distortions or vacancy formation energies. Can an SQS chosen only by its energy error also predict these accurately? To answer this, we compute each property with eSEN for the 43 FCC binaries of Sec. IV at $x = 1/4$, $1/2$ and $3/4$, in the 16-atom SQSs of Sec. IV and in random 128-atom cells (Appendix O). In some alloys (mostly Al compound formers) the random cells leave the ideal lattice when the atoms are relaxed. There is then no random alloy on the lattice to compare with, so these alloys are left out of the distortions, elastic constants and vacancy energies. Appendix O lists them, with a few other alloys left out for similar reasons.

An SQS should reproduce well the properties that are averages over the whole cell, and the SQS chosen by energy weights does. In the median chemistry its elastic constants are within about 1% of those of the random 128-atom cells, and the mean vacancy formation energies, the volume and the bulk modulus are also close (Fig. 5). On the vacancy energy, the volume and the bulk modulus it is closer to the random 128-atom cells than most random 16-atom cells are. On $C_{44}$ it is about as close as a typical one. With only 4 to 12 sites of each species, a single 16-atom SQS gives the mean vacancy formation energy accurately, but the distribution of vacancy energies needs several independent cells or a larger one.

Local distortions are reproduced less well. In the median chemistry the relaxation energy (the energy released when the atoms relax at fixed cell) and the root-mean-square (RMS) displacement of the atoms differ from those of the random cells by 4 to 13%. In random cells of up to 2,048 atoms in five of the binaries (Appendix O), the relaxation energy converges quickly with cell size, and our 16-atom SQS agrees with its limit. The RMS displacement converges more slowly, as $1/L$ in the cell edge $L$, as in ionic solids [42]. Our SQS underestimates it by about 20%, but a random 128-atom cell, a size typical of such studies [43], does hardly better.

For these properties energy weights have no systematic advantage over matching three pair shells. Figure 5 compares, at $x = 1/2$, the SQS chosen by energy weights with three SQSs chosen by their correlations alone. The SQS that matches only the first two pair shells is the farthest from the random cells on every property, two to five times as far as ours in the median chemistry. The SQS that matches the first three pair shells does as well as ours overall. It is closer on the displacements and $C_{44}$ but farther on the volume. The SQS that `mcsqs` finds most often is about as close as ours or farther on each property.

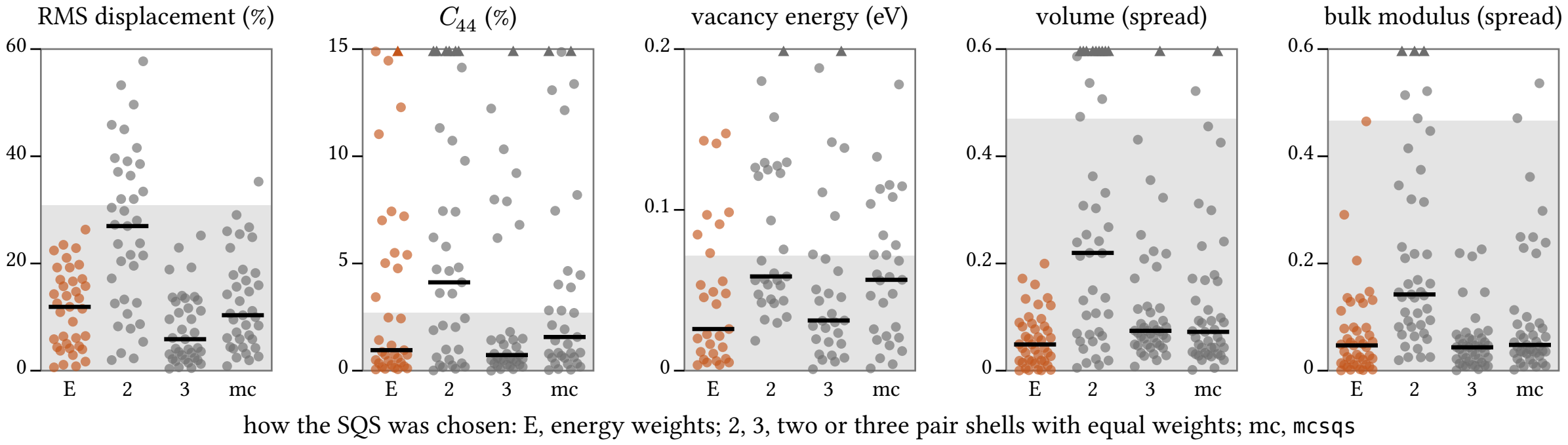

FIG. 5. How far each 16-atom SQS is from the mean of the random 128-atom cells, for each FCC binary at $x = 1/2$. Each dot is one chemistry, and the black tick is the median. From left: the root-mean-square displacement of the atoms in a relaxation at fixed cell and the elastic constant $C_{44}$ (relative difference, %), the mean vacancy formation energy of the second species (eV), and the volume and bulk modulus (in units of their spread over the training set). Triangles mark values above the top of the axis. The gray band ends at the expected distance of a random 16-atom cell in the median chemistry. Orange: the SQS chosen by energy weights (Sec. IV), which is also the best cell for equal weights on ten pair and four triplet shells. Gray: an SQS that matches the first two pair shells exactly and one that matches three, each one of the many that do, and the cell that `mcsqs` finds most often. Chemistries whose random cells rearrange are left out of the first three panels. The $C_{44}$ and vacancy panels leave out a few more (Appendix O).

Each property may depend on the correlations in its own way. Several of the properties we computed are derivatives or differences of the energy, but an SQS that reproduces the energy of the random alloy need not reproduce how that energy changes with strain, volume, atomic displacements or defects. As with the energy, weighting the correlation errors by the coefficients of a cluster expansion of the property itself could choose an SQS for that property. However it is chosen, a small periodic cell is limited by its size, and properties sensitive to long-range displacements or collective rearrangements need larger cells.

# VII. Conclusion

The random-alloy energy $\langle E \rangle$ of a cluster expansion fitted to cells of at most 16 atoms agrees with the energies of random cells of 1,024 atoms, and a single 16-atom SQS chosen by its energy is about as accurate as such a large random cell. With the energies of many chemistries in hand, each correlation can be weighted by its effect on the energy. SQSs chosen with these energy weights are at least as accurate as those of the same size chosen by any correlation-based rule we tried. Equal weights can do as well on FCC and BCC, but only with a list of shells that the energies are needed to find, and on HCP every list we tried is worse. The coefficients differ from one alloy to the next, but an SQS chosen on many chemistries also serves a new one. From $x = 1/4$ to $3/4$ its typical error for a new chemistry is less than one-fifth of $\sigma_E$, the standard deviation of the alloy's formation energies, on every lattice.

A small SQS is sufficient at $x = 1/2$ and for three to five species. At $x = 1/2$ the larger cells of ATAT's library are no more accurate than our 16-atom SQSs. Away from $x = 1/2$ larger cells can help, and our 32-atom FCC and HCP SQSs are as accurate as ATAT's cells or more. Where one SQS is least accurate, an SSOS has a third of its error for HCP binaries and typically half for three to five species, at 2 to 5 times the cost.

For other properties that are averages over the whole cell, the SQS chosen by energy weights does well, but no better than one that matches three pair shells. Local lattice distortions are reproduced less well, and a 16-atom SQS has too few sites to give the spread of vacancy energies.

The idea behind an SQS [1] is unchanged here. What is new is that, with machine-learned interatomic potentials, we can compute the energies of many chemistries cheaply enough to set the weight of each correlation. The methodology can be extended to systems and properties for which cluster expansion coefficients can be determined, for example alloys with several sublattices such as oxides, multicomponent alloys away from the equiatomic composition, properties other than the energy, and non-random states with chemical short-range order.

Our recommended SQSs and SSOSs are in the Supplemental Material [44] as structure files, and Table I in the Appendix gives the error to expect from each for a new chemistry. For three to five species the elements go on the labels A, B, C, and so on, in the order of their Mendeleev numbers, and the errors are for that assignment. We hope that these cells save others a search, and that the approach is useful in these other settings.

# Data availability

The SQSs and SSOSs of Table I are in the Supplemental Material [44] (archive `sqs_cells.zip`) as CIF, VASP POSCAR and ATAT `str.out` files, named by kind (`sqs` or `ssos`), lattice, number of atoms and contents of the cell (for example `sqs_fcc_32atoms_A20B12.cif` for the FCC SQS at $x = 3/8$ and `sqs_fcc_15atoms_A3B3C3D3E3.cif` for the FCC quinary SQS). The species carry the placeholder labels A, B, C, D and E, and $x$ is the fraction of B. For three to five species, the elements must be assigned to these labels in the order of their Mendeleev numbers, listed in Appendix M. The reported errors are for that assignment.

# Conflicts of interest

G. Hart is the co-developer of UNCLE, a commercial cluster-expansion code distributed by Materials Design. D. Reith is an employee of Materials Design, the exclusive worldwide commercial distributor of VASP. VASP, developed by VASP Software GmbH, was used for the DFT calculations reported here. Materials Design had no role in the design of the study, the calculations, the analysis, or the preparation of the manuscript, and no other Materials Design software or products were used.

# AI use disclosure

We used Claude (Anthropic; Claude Opus models through the Claude Code command-line tool, 2026) throughout this work. Under our direction it wrote and ran the analysis code: the cluster-expansion fits, the screening of candidate SQSs, the SSOS searches and the scripts that draw the figures. It also prepared and submitted the uMLIP calculations on the BYU supercomputer. Though it assisted in drafting and writing, the final text is human-driven and was revised many times over. We checked the code by independent tests: it reproduces the published SSOS of Jiang and Uberuaga [13], hand calculations of individual sets, and an exact solver of the constrained least-squares problem (Appendix Q). We take full responsibility for the paper.

# Appendix

The analysis code was written and run with the AI assistant Claude under our direction, as described in the AI use disclosure.

## A. The recommended cells

Table I lists the SQSs and SSOSs we recommend, with the error to expect from each for a new chemistry. Their structure files are in the Supplemental Material (Data availability) as VASP POSCAR, ATAT `str.out` and CIF files. Each file gives the structure in a Minkowski-reduced cell, with the atoms on the ideal lattice sites and the lattice parameter set to 1.

Table I. Recommended SQSs and SSOSs for the random alloy, one structure per line. The binaries are at the fraction $x$ of B. One SQS serves both $x$ and $1 - x$ (at $1 - x$ with A and B exchanged), and its errors are over both compositions. Each cell at $x = 1/2$ is its own exchange. On FCC the recommended SQS has 32 atoms at $x = 1/8$ and $3/8$ and 16 atoms at $1/4$ and $1/2$, where the two sizes are equivalent, and the second block of FCC rows gives the SQS of the other size. On HCP at $x = 1/2$ an SSOS of three structures follows the SQS (on FCC and BCC no binary SSOS improves on the SQS by more than the resolution). The alloys of three, four and five species (sp.) are equiatomic, each with one SQS and an energy-fitted SSOS of four structures. $w$ is the weight of each structure of an SSOS and $N$ its number of atoms. The structure files in the Supplemental Material are named by kind (`sqs` or `ssos`), lattice, number of atoms and contents of the cell, for example `sqs_fcc_32atoms_A28B4` at $x = 1/8$, `sqs_fcc_32atoms_A4B28` at $7/8$ and `ssos_fcc_1of4_15atoms_A5B5C5` for structure 1 of the FCC ternary SSOS. For three to five species

the elements go on A, B, C, and so on in the order of their Mendeleev numbers (Appendix M). “Error” is the held-out error (Sec. IV) in units of $\sigma_E$, the error to expect for a new chemistry, and “largest” the largest error for one chemistry. For an SSOS both are on its first line. The rows cover 43 FCC, 22 BCC and 75 HCP binaries, and 120, 210 and 252 FCC, 55, 70 and 56 BCC, and 82, 126 and 125 HCP alloys of three, four and five species (Appendix L). All errors come from the eSEN energies of the chosen structures.

| | $x$ | | $w$ | $N$ | error | largest |
|---|---|---|---|---|---|---|
| FCC | $1/8, 7/8$ | SQS | | 32 | 0.037 | 0.19 |
| | $1/4, 3/4$ | SQS | | 16 | 0.075 | 0.26 |
| | $3/8, 5/8$ | SQS | | 32 | 0.033 | 0.18 |
| | $1/2$ | SQS | | 16 | 0.083 | 0.20 |
| FCC | $1/8, 7/8$ | SQS | | 16 | 0.17 | 0.39 |
| | $1/4, 3/4$ | SQS | | 32 | 0.031 | 0.17 |
| | $3/8, 5/8$ | SQS | | 16 | 0.17 | 0.47 |
| | $1/2$ | SQS | | 32 | 0.043 | 0.12 |
| BCC | $1/8, 7/8$ | SQS | | 16 | 0.023 | 0.04 |
| | $1/4, 3/4$ | SQS | | 16 | 0.073 | 0.23 |
| | $3/8, 5/8$ | SQS | | 16 | 0.042 | 0.09 |
| | $1/2$ | SQS | | 16 | 0.049 | 0.12 |
| HCP | $1/8, 7/8$ | SQS | | 32 | 0.10 | 0.40 |
| | $1/4, 3/4$ | SQS | | 32 | 0.065 | 0.22 |
| | $3/8, 5/8$ | SQS | | 32 | 0.054 | 0.18 |
| | $1/2$ | SQS | | 16 | 0.13 | 0.42 |
| | | SSOS 1 | 0.516 | 16 | 0.041 | 0.15 |
| | | SSOS 2 | 0.334 | 10 | | |
| | | SSOS 3 | 0.150 | 18 | | |
| FCC | 3 sp. | SQS | | 12 | 0.080 | 0.29 |
| | | SSOS 1 | 0.416 | 15 | 0.032 | 0.10 |
| | | SSOS 2 | 0.242 | 12 | | |
| | | SSOS 3 | 0.206 | 12 | | |
| | | SSOS 4 | 0.135 | 15 | | |
| BCC | 3 sp. | SQS | | 15 | 0.097 | 0.35 |
| | | SSOS 1 | 0.383 | 12 | 0.033 | 0.11 |
| | | SSOS 2 | 0.318 | 15 | | |
| | | SSOS 3 | 0.153 | 15 | | |
| | | SSOS 4 | 0.146 | 15 | | |
| HCP | 3 sp. | SQS | | 24 | 0.12 | 0.36 |
| | | SSOS 1 | 0.296 | 30 | 0.052 | 0.16 |
| | | SSOS 2 | 0.170 | 24 | | |
| | | SSOS 3 | 0.386 | 30 | | |
| | | SSOS 4 | 0.148 | 30 | | |
| FCC | 4 sp. | SQS | | 12 | 0.070 | 0.25 |
| | | SSOS 1 | 0.244 | 16 | 0.033 | 0.15 |
| | | SSOS 2 | 0.353 | 16 | | |
| | | SSOS 3 | 0.177 | 16 | | |
| | | SSOS 4 | 0.226 | 16 | | |
| BCC | 4 sp. | SQS | | 16 | 0.058 | 0.14 |
| | | SSOS 1 | 0.411 | 16 | 0.028 | 0.09 |
| | | SSOS 2 | 0.306 | 16 | | |
| | | SSOS 3 | 0.194 | 16 | | |
| | | SSOS 4 | 0.088 | 16 | | |
| HCP | 4 sp. | SQS | | 32 | 0.11 | 0.45 |
| | | SSOS 1 | 0.292 | 32 | 0.060 | 0.21 |
| | | SSOS 2 | 0.186 | 32 | | |
| | | SSOS 3 | 0.296 | 28 | | |
| | | SSOS 4 | 0.226 | 20 | | |
| FCC | 5 sp. | SQS | | 15 | 0.10 | 0.56 |
| | | SSOS 1 | 0.344 | 15 | 0.057 | 0.42 |
| | | SSOS 2 | 0.247 | 15 | | |
| | | SSOS 3 | 0.218 | 15 | | |
| | | SSOS 4 | 0.191 | 15 | | |
| BCC | 5 sp. | SQS | | 15 | 0.044 | 0.11 |
| | | SSOS 1 | 0.348 | 10 | 0.021 | 0.09 |
| | | SSOS 2 | 0.333 | 10 | | |
| | | SSOS 3 | 0.193 | 15 | | |

| | $x$ | | $w$ | $N$ | error | largest |
|---|---|---|---|---|---|---|
| | | SSOS 4 | 0.125 | 10 | | |
| HCP | 5 sp. | SQS | | 30 | 0.10 | 0.34 |
| | | SSOS 1 | 0.350 | 30 | 0.052 | 0.20 |
| | | SSOS 2 | 0.358 | 20 | | |
| | | SSOS 3 | 0.128 | 20 | | |
| | | SSOS 4 | 0.163 | 30 | | |

## B. The alloys, the alloys left out and the resolution

The FCC binaries are the 45 pairs of Ag, Al, Au, Co, Cu, Ir, Ni, Pd, Pt and Rh. The BCC binaries are the 28 pairs of Cr, Mo, Nb, Ta, Ti, V, W and Zr, and the HCP binaries the 91 pairs of Be, Cd, Co, Hf, Mg, Os, Re, Ru, Sc, Tc, Ti, Y, Zn and Zr.

Every score leaves out the alloys whose energies vary by less than the two potentials differ, that is, in which $\sigma_E$ is smaller than the median difference between the GRACE-2L and eSEN formation energies of the training cells. Most of these alloys are nearly ideal, and in them every reasonable SQS (any candidate whose score is within $0.05\sigma_E$ of the best) is within 5 meV/atom of $\langle E \rangle$. In the rest the two potentials disagree about the energies themselves. In every alloy left out, the SQS chosen by energy weights is within 5 meV/atom of $\langle E \rangle$.

The rule removes Ir–Rh and Pd–Pt on FCC, 6 of the 28 BCC alloys (Mo–Nb, Mo–W, Nb–Ta, Nb–Ti, Ta–V and Ti–V) and 16 of the 91 HCP alloys (Cd–Mg, Hf–Re, Hf–Sc, Hf–Zr, Mg–Sc, Mg–Y, Os–Ru, Os–Tc, Os–Ti, Os–Zr, Re–Tc, Re–Ti, Re–Zr, Sc–Zr, Tc–Ti and Ti–Zr). Of these 24 binaries, 18 are nearly ideal. The other six (Mo–Nb and Ta–V on BCC, and Hf–Re, Os–Ti, Os–Zr and Re–Zr on HCP) have $\sigma_E$ of 15 to 44 meV/atom. Of the alloys of three to five species the rule removes three ternaries, Ta–Ti–V on BCC and Re–Tc–Ti and Hf–Os–Zr on HCP.

With the alloys above left out, the resolution of the scores is $0.07\sigma_E$ for the FCC binaries, $0.05\sigma_E$ for the BCC and HCP binaries, $0.025\sigma_E$ for the ternaries and $0.03\sigma_E$ for the quinaries. We take the quinaries’ value for the quaternaries.

## C. Size of the binary expansions

Each binary expansion has 2,000 cluster functions, chosen for that alloy from a pool of 20,000 by a search for the best fit to its energies. Every correlation of the random alloy vanishes at $x = 1/2$, so there the SQS chosen with as few as 125 functions is the same as with 2,000 on FCC, and an equivalent one on BCC and HCP. At $x = 1/8$ and $7/8$ the random-alloy correlations of long clusters are still sizeable, and $\langle E \rangle$ changes by more than $0.05\sigma_E$ until 600 to 1,100 functions, depending on the lattice. Beyond 1,500 functions, $\langle E \rangle$ comes no closer to the mean energy of random cells of about 1,000 atoms.

## D. The two potentials

We compute every energy with eSEN and use GRACE-2L only in the rule above that leaves out alloys. In our benchmark, eSEN had the second lowest mean absolute error in formation energy against AFLOW of fourteen models. With reference energies matched to AFLOW’s, its average error was 2 meV/atom above the average disagreement between the databases. In comparison, GRACE-2L’s average error was 7 meV/atom above this disagreement [33]. Thus, the difference between the two models is smaller than that between their respective reference databases (AFLOW and OMat24). This is unsurprising, given that both are trained on the same OMat24 DFT data [45], so this agreement does not show that either is right.

## E. A check against DFT

We chose three binaries on each lattice, Al–Pt, Al–Cu and Ag–Au on FCC, V–Zr, Mo–Ta and Nb–W on BCC, and Hf–Ru, Zn–Zr and Re–Ru on HCP. On each lattice the first has a large spread of formation energies, the second an intermediate one, and the third is nearly ideal. None is magnetic in DFT, and the noise-level rule keeps all nine. At $x = 1/2$, and on FCC also at $x = 1/4$ and $3/4$, we computed the energies of the cells in Table II. They are the SQS chosen by eSEN’s energy weights, the cell chosen by equal weights on six pair and two triplet shells, a cell that matches the first two pair shells exactly (the median by its score of the many that do), and ATAT’s 32-atom library cell on FCC and for Zn–Zr.

We computed the DFT energies with VASP 6.4.3 [46], using the PBE functional [47], the PAW setups [48, 49] chosen by the Materials Project [50], a plane-wave cutoff of 520 eV, a k-point spacing of 0.15 $Å^{-1}$ and the tetrahedron method with Blöchl corrections, without spin polarization. As with the potentials, the atoms stay on the ideal sites and only the volume is relaxed. We relaxed it by one Newton step from the pressure at the Vegard volume, which leaves each cell within 0.31 meV/atom of its minimum. With a k-point spacing of 0.12 $Å^{-1}$, the energies of four Ag–Au and three Nb–W cells relative to one another change by at most 0.7 meV/atom.

DFT has no cluster expansion, and so no $\langle E \rangle$ of its own. We take DFT’s $\langle E \rangle$ from four to six random cells of 32 atoms (36 on HCP) per alloy and composition. Their mean is not $\langle E \rangle$, because each holds exactly $xN$ atoms of one kind (Sec. III), so we add eSEN’s offset between the same random cells and its own $\langle E \rangle$. A difference between two cells of one alloy needs no $\langle E \rangle$.

Where eSEN finds a large difference between two cells, DFT finds it too. In Hf–Ru, on HCP, the cell chosen by equal weights on six pair and two triplet shells is 40 meV/atom from $\langle E \rangle$ in DFT and 37 meV/atom with eSEN, and the SQS is 1 meV/atom from it in DFT and 9 meV/atom with eSEN. These two Hf–Ru cells, the SQS and the cell that matches two pair shells, are the only ones in which DFT and eSEN differ by more than 5 meV/atom.

Table II. Energy of each cell of the DFT check relative to $\langle E \rangle$, in meV/atom, in DFT and with eSEN, in that order. $\sigma_E$ is the standard deviation of the alloy’s eSEN formation energies, in meV/atom. The first column of cells is the SQS chosen by eSEN’s energy weights (Sec. IV). “Two pair shells” is a cell that matches the first two pair shells of the random alloy exactly, the median by its score of the many that do. “Six pairs, two triplets” is the cell chosen by equal weights on six pair and two triplet shells. On FCC at $x = 1/2$ two cells match these exactly, and this column shows one of them. ATAT’s library cells have 32 atoms. DFT’s $\langle E \rangle$ is the mean of its random cells, corrected with eSEN (text).

| alloy | $x$ | $\sigma_E$ | SQS | two pair shells | six pairs, two triplets | ATAT library |
| --- | --- | --- | --- | --- | --- | --- |
| Al–Pt | 1/4 | 103.2 | −1.7/6.1 | −4.3/−2.9 | −9.8/−6.3 | −2.8/1.1 |
| Al–Pt | 1/2 | 103.2 | −13.3/−11.9 | −15.2/−14.3 | 2.1/−1.2 | 0.5/3.4 |
| Al–Pt | 3/4 | 103.2 | 1.8/1.7 | −6.0/−6.2 | −2.6/−1.2 | 2.0/1.8 |
| Al–Cu | 1/4 | 39.6 | −1.8/−1.6 | −3.4/−0.3 | −2.3/0.7 | −3.6/−1.2 |
| Al–Cu | 1/2 | 39.6 | 0.9/−0.8 | 3.0/0.9 | 6.5/2.6 | 1.8/0.9 |
| Al–Cu | 3/4 | 39.6 | −4.1/−2.7 | −6.6/−6.3 | −6.7/−5.9 | −3.3/−1.4 |
| Ag–Au | 1/4 | 7.5 | −0.4/−0.4 | −1.1/−0.6 | −1.2/−0.5 | −0.2/0.1 |
| Ag–Au | 1/2 | 7.5 | −1.5/−0.5 | −0.3/0.0 | −2.4/−0.2 | 0.0/−0.2 |
| Ag–Au | 3/4 | 7.5 | −0.5/−0.3 | −0.7/−0.3 | −0.7/−0.3 | −0.2/0.1 |
| V–Zr | 1/2 | 43.4 | 3.7/1.1 | 2.5/2.0 | 2.3/−0.1 | – |
| Mo–Ta | 1/2 | 22.1 | 1.6/−0.5 | −1.2/−2.7 | 1.2/0.0 | – |
| Nb–W | 1/2 | 11.8 | 0.0/−0.3 | −0.8/−1.0 | −0.2/−0.1 | – |
| Hf–Ru | 1/2 | 51.3 | 1.3/9.4 | −15.9/−6.4 | −39.8/−36.8 | – |
| Zn–Zr | 1/2 | 24.9 | 1.9/5.0 | −10.3/−13.8 | −15.1/−15.4 | 1.1/−0.6 |
| Re–Ru | 1/2 | 6.5 | 3.0/1.2 | 2.9/0.4 | −1.4/−2.3 | – |

## F. Mirror images

eSEN gives a chiral cell (one with no mirror plane and no inversion center) and its mirror image different energies, although the two are the same crystal and DFT gives them the same energy. The difference is usually less than half a meV/atom but reaches 13 meV/atom in a few cells. We therefore give each chiral cell of Secs. IV and V the average of the energies of the cell and its inverted copy.

The averaging changes no conclusion of the main text. We tested it with each expansion’s cluster functions held fixed. Every SQS was the same cell after averaging as before, except the one for four species on HCP, whose new cell had tied with the old one. The largest change in the error of any SQS or SSOS was $0.02\sigma_E$, less than half the resolution for binaries, and for three to five species no error changed by more than $0.005\sigma_E$. We did not average the random cells of Sec. III, where the average would change the energy of a 1,024-atom cell by at most $0.002\sigma_E$, ATAT’s 36-atom ternary cell, or the relaxed properties of Sec. VI. As a check on the last, we relaxed the mirror images of the three SQSs of Sec. VI in five alloys. The elastic constants changed by 0.1% and the vacancy energies by 0.002 eV in the median, and by at most 3% and 0.012 eV.

## G. Relaxation of the atoms

To see how far energies on the ideal lattice are from relaxed ones, we relaxed about 600 cells of up to 16 atoms in each of six FCC binaries completely with eSEN (positions and cell shape free, forces below 0.01 eV/Å). An SQS is compared with the random alloy at the same composition, so we removed from each cell’s change in energy the part that varies smoothly with composition (a quartic in $x$). The median of what remains, measured from the volume-relaxed minimum, is $0.01\sigma_E$ in Ag–Au, $0.13\sigma_E$ in Au–Pt and Al–Cu, 0.15 to $0.16\sigma_E$ in Al–Pd and Al–Ni, and $0.36\sigma_E$ in Ag–Ni, where it also reorders the cells (Spearman rank correlation 0.37). The median $|\text{GRACE-2L} - \text{eSEN}|$ difference over the 70,452 training cells is 0.8, 7.9, 5.7, 10.8, 7.5 and 6.1 meV/atom in Ag–Au, Au–Pt, Al–Cu, Ag–Ni, Al–Pd and Al–Ni. Relaxing the volume alone recovers little of it. Relaxing the atoms and the cell as well changes the energies of cells of the same composition relative to one another by less than the disagreement between the two models in Ag–Au, Au–Pt and Al–Cu (0.1 to 0.9 times it), and by 1.2 to 2.3 times it in Ag–Ni, Al–Pd and Al–Ni. In Ag–Ni, Al–Ni and Al–Pd, 10 to 21% of the cells leave the FCC lattice when relaxed.

## H. Random cells

Figure 6 shows the random cells of Sec. III. The shape of every cell has the full cubic symmetry of the lattice, so no direction is special in the shape. The random decoration of the sites then breaks that symmetry. At every size, chemistry and composition we drew 48 cells independently (12 at 1,024 atoms).

To extrapolate the mean energy of the random cells to infinite size, we subtract from each cell’s energy the prediction of a short-range expansion whose clusters all fit inside the cell, and add back that expansion’s exact random-alloy average. This lowers the standard errors of the means by a factor of 7 to 15. We then fit $b + c/N$ to the means at 128, 256 and 1,024 atoms. Extrapolated to infinite size, the random cells differ from $\langle E \rangle$ by at most $0.05\sigma_E$, within the resolution of the scores.

The shift from the exact count of atoms comes from the occupation of the sites. In the random alloy every site is occupied independently, so the number of atoms of each kind in a finite region fluctuates. Our cells instead contain exactly $xN$ atoms of one kind on $N$ sites. Once one site is occupied by such an atom, only $xN - 1$ of them remain for the other $N - 1$ sites, so each of those sites is slightly less likely to be occupied by one. A pair of sites is therefore slightly more likely to be occupied by unlike atoms than in the random alloy, at every distance. In terms of the site variables $s = \pm 1$, the average of $s_i s_j$ over pairs of sites in such a cell is $(N(2x - 1)^2 - 1)/(N - 1)$ instead of $(2x - 1)^2$, lower by $4x(1 - x)/(N - 1)$. In most of the compound formers and in Ag–Au the pair interactions favor unlike neighbors, so the extra unlike pairs lower the energy of the cell. In a *phase-separating* alloy, one in which no cell has a negative formation energy (Au–Pt and Ag–Ni), they favor like neighbors, and the energy rises. In 32-atom cells at $x = 1/2$ this shift accounts for nearly all of the difference from $\langle E \rangle$ in Al–Pd and Ag–Au and for about half of it in Al–Ni and Au–Pt. It does not explain the shift in Al–Cu or Ag–Ni.

Ag–Ni is phase-separating, but its small random cells lie below $\langle E \rangle$ (Fig. 1). There an effect of the small cells’ periodicity, which the cluster expansion evaluated on the same cells also shows, outweighs the shift caused by the exact count of atoms in each cell.

The random cells also show that the expansion’s prediction cannot always stand in for an eSEN energy. At every size the expansion’s predictions differ from some of eSEN’s means by more than the resolution, most of all for Ag–Ni.

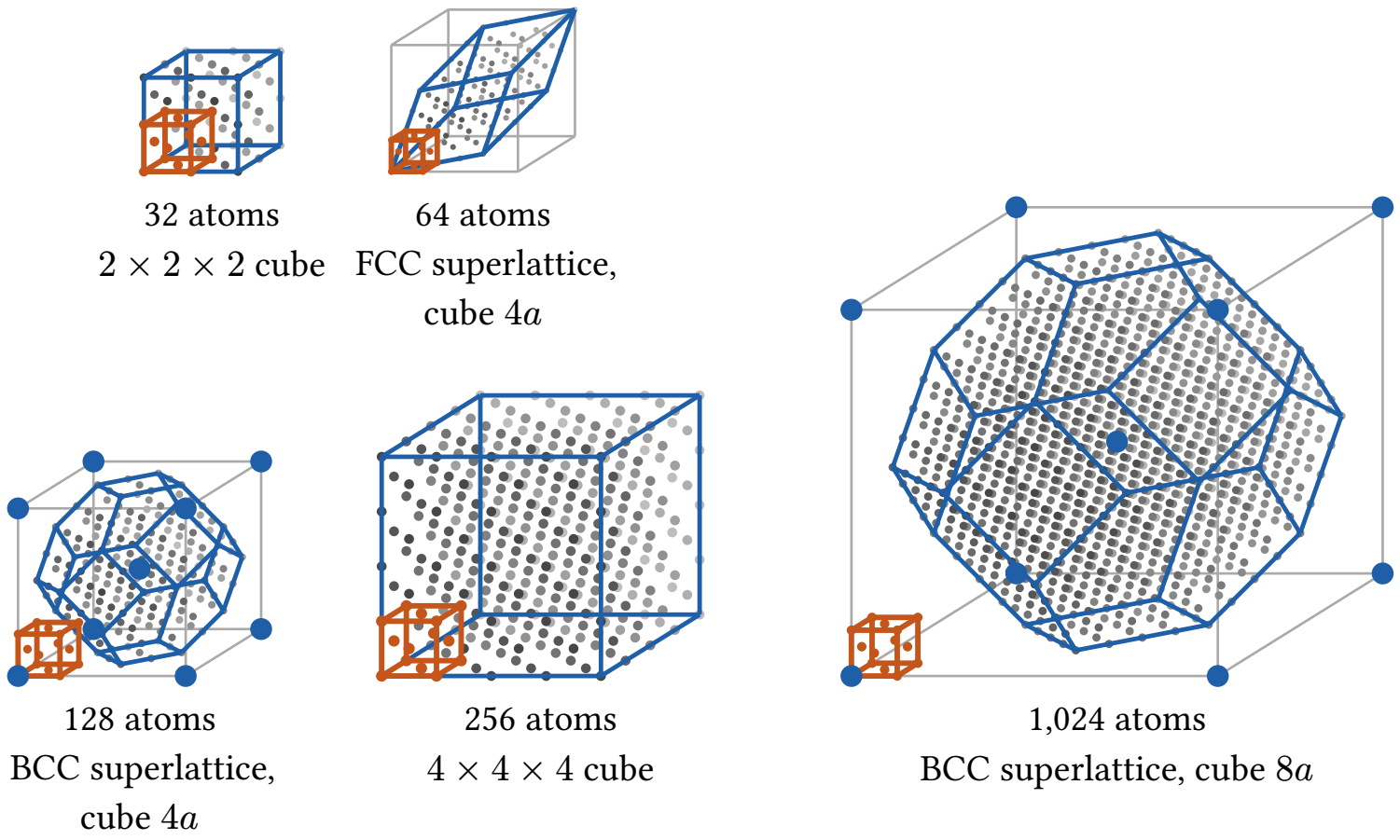

FIG. 6. The random cells of Sec. III with every lattice site, drawn larger as the cell grows but not to scale ($a$ is the FCC lattice constant). Blue: the cell. Orange: one conventional cube of the FCC lattice (4 atoms), for scale. Gray: the cube of the cell’s superlattice. Dots: the lattice sites, darker in front. Sites on the far faces repeat those on the near ones. The 32- and 256-atom cells are cubes of $2 \times 2 \times 2$ and $4 \times 4 \times 4$ conventional unit cells. The 64-atom cell is the primitive cell of a face-centered cubic superlattice with cube edge $4a$. The 128- and 1,024-atom cells are primitive cells of body-centered cubic superlattices with cube edges $4a$ and $8a$. They are drawn as the Wigner–Seitz cell of the superlattice, a truncated octahedron centered in the cube, and the large blue dots at the corners and center of the cube are the superlattice points.

Figure 7 shows that the scatter of the energies of single random cells falls as $1/\sqrt{N}$.

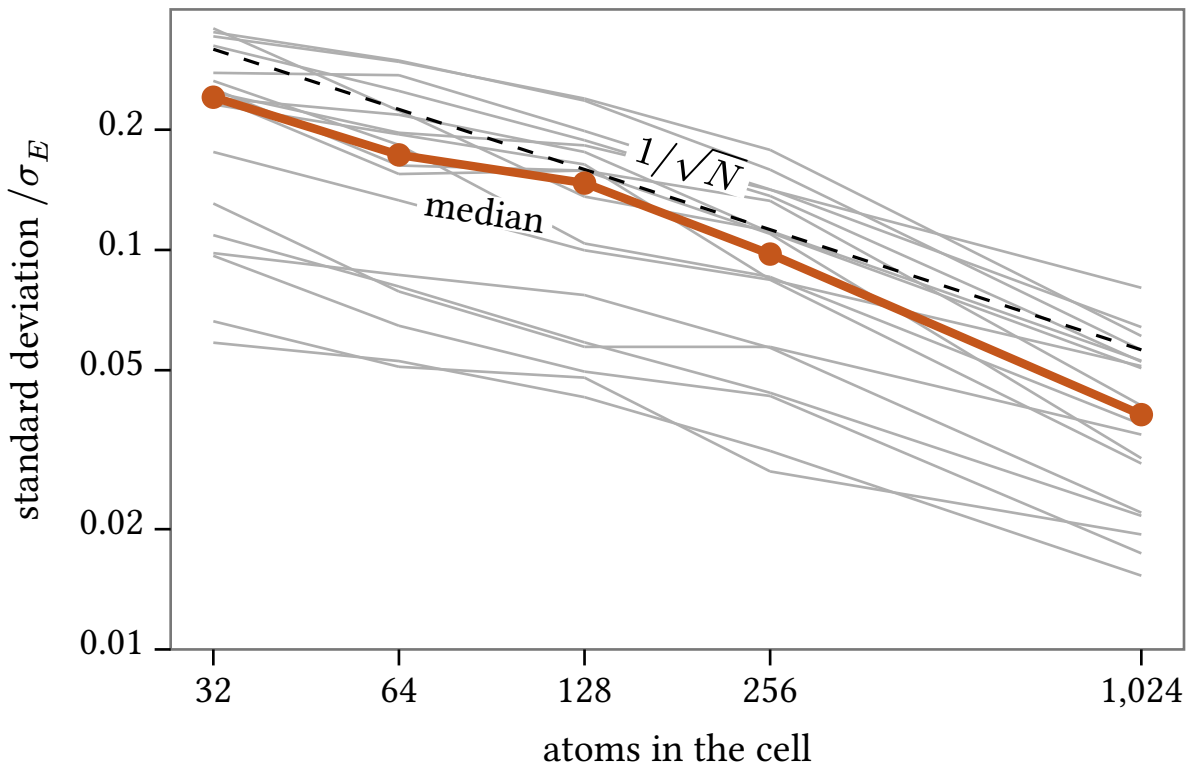

FIG. 7. The standard deviation of the energies of single random FCC cells against the number of atoms $N$ in the cell, in units of $\sigma_E$. Each thin gray line is one of the six chemistries at one of the three compositions. The orange line is their median. The dashed line falls as $1/\sqrt{N}$, as expected if every site contributed independently. The scatter falls by a factor of six from 32 to 1,024 atoms.

## I. Cells outside the training set

To measure the expansion’s error on cells it was not fitted to, we computed with eSEN, in every chemistry, the energies of 240 to 350 cells per lattice that are not in the training set, at $x = 1/4$ to $3/4$. They are cells of up to 16 atoms (32 on HCP) whose shapes are not among the training cells, cells of 24 and 32 lattice sites, and on HCP new arrangements on the training cells. The expansion’s prediction misses the eSEN energy by 0.09 to $0.17\sigma_E$ (root mean square) on FCC, 0.13 to $0.18\sigma_E$ on BCC and 0.05 to $0.10\sigma_E$ on HCP, compared with 0.02 to $0.03\sigma_E$ on the training cells. The error grows with the difference in size of the two elements (rank correlation about 0.8 on FCC and BCC), and it is two to four times larger in elongated cells than in compact ones. The cells are not extrapolations in the statistical sense, since their leverage in each fit is low.

For binary alloys, each SQS at $1 - x$ is the SQS at $x$ with its two species exchanged, and each SQS at $x = 1/2$ is its own exchange, so either choice of which species to call A gives the same energy. The candidates of Sec. IV are training cells and their copies with the two species exchanged. We computed the energy of every copy that could compete, and every score of Sec. IV uses eSEN energies, except that the exchanged copies of some of the equal-weight cells in Fig. 2 were scored with the expansion.

On HCP at $x = 1/8$, $1/4$ and $3/8$ (and $1 - x$) the training set holds few cells of 24 and 32 atoms (none at $x = 1/8$). There we screened every arrangement of the training cells of 24 and 32 atoms through the expansions and computed the best 40 to 140 with eSEN.

On FCC the training set holds no cell of more than 16 atoms. We screened every arrangement on 173 of the 177 distinct cells of 32 sites through the expansions, and computed the best 40 to 140 at each composition with eSEN. The four cells left out are needles, longer than any training cell. At $x = 1/2$ we screened only the arrangements that are their own species exchange. On both lattices the cells to compute were picked with every alloy’s expansion. Picking them again for each left-out alloy without its own expansion changes no held-out error by more than $0.001\sigma_E$.

## J. Stability of the choice

Leaving out any one chemistry changes the chosen SQS to one of at most five candidates. Leaving out every alloy of one element, instead of one alloy, changes the held-out errors by at most $0.03\sigma_E$. At $x = 3/8$ and $5/8$, the 95% bootstrap interval of the margin by which ATAT’s 32-atom FCC library cells are better than our 16-atom SQSs is $0.03\sigma_E$ to $0.15\sigma_E$.

## K. Errors alloy by alloy

An average over the alloys can hide a cell that is accurate in most of them and far off in a few. Figure 8 shows the error in each FCC binary of our SQSs and of the cells of ATAT’s library at every composition, and Fig. 9 the same for the HCP binaries.

On FCC our 32-atom SQSs are never worse than ATAT’s 32-atom cells by more than the resolution, and their largest error at any composition is $0.09\sigma_E$. They are better in 4, 6 and 19 of the 43 alloys at $x = 1/8$, $3/8$ and $1/2$, and equivalent in all of them at $x = 1/4$. At $x = 1/2$ ATAT’s cell is within $0.1\sigma_E$ of $\langle E \rangle$ in 25 of the 43 alloys, but 0.24 to $0.59\sigma_E$ from it in eleven, ten of them pairs of Co, Ni, Cu, Ir, Pd, Pt and Rh. Without these eleven, its root-mean-square error would drop from 0.21 to $0.09\sigma_E$. The three FCC alloys of Table II are among those in which it does well. Our 16-atom SQSs are worse than ATAT’s cells in 24, 9 and 22 alloys at $x = 1/8$, $1/4$ and $3/8$, and at $x = 1/2$ they are better in 16 and worse in two.

On HCP our 32-atom SQSs are better than ATAT’s cells in 6, 30 and 12 of the 75 alloys at $x = 1/8$, $1/4$ and $3/8$, and worse in 12, 1 and 4. At $x = 1/8$, where ATAT’s cell has 64 atoms, the two are equivalent on average (0.080 and $0.075\sigma_E$). At $x = 1/2$ our 16-atom SQS is better than ATAT’s 32-atom cell in 29 alloys and worse in 14.

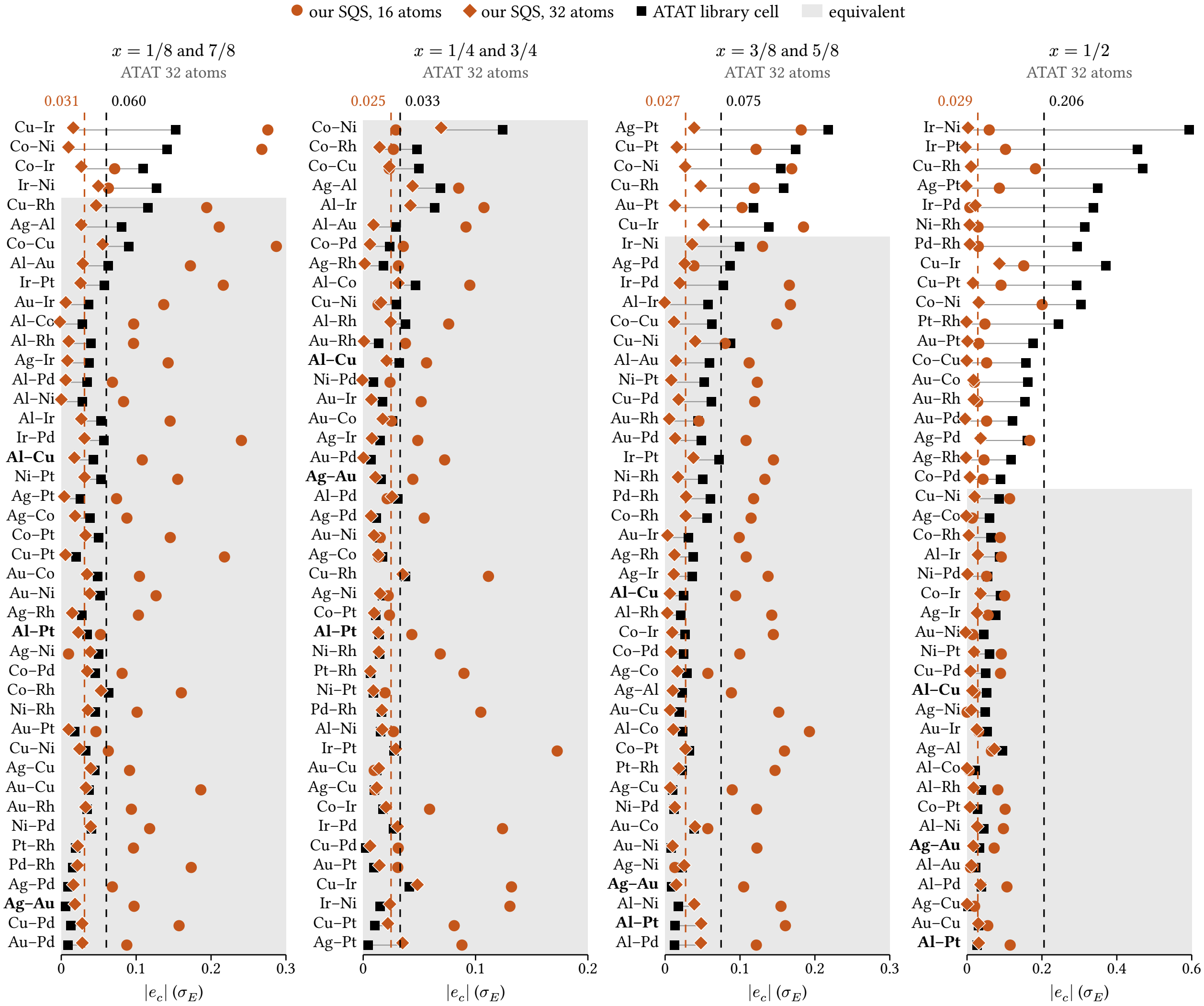

FIG. 8. Energy error of our SQSs and of the 32-atom cells of ATAT's library [37] in each of the 43 FCC binaries. Away from $x = 1/2$ each error is the root mean square over $x$ and $1 - x$. At $x = 1/2$ it is the root mean square over the two assignments of the species, except for our 16-atom SQS, which is its own exchange. Diamonds: our 32-atom SQSs (Sec. IV). Circles: our 16-atom SQSs. Those of Table I have 32 atoms at $x = 1/8$ and $3/8$ and 16 at $1/4$ and $1/2$. Squares: ATAT's cells. Rows run from the alloys in which our 32-atom SQS is better than ATAT's cell (top) to those in which ATAT's cell is better (bottom), and in the gray rows the two are equivalent. Dashed lines and the numbers above them: root mean square over the alloys for our 32-atom SQS (orange) and ATAT's cell (black). Our SQSs are scored as chosen with every alloy included, and Fig. 3 gives their held-out errors. Bold: the alloys of Table II.

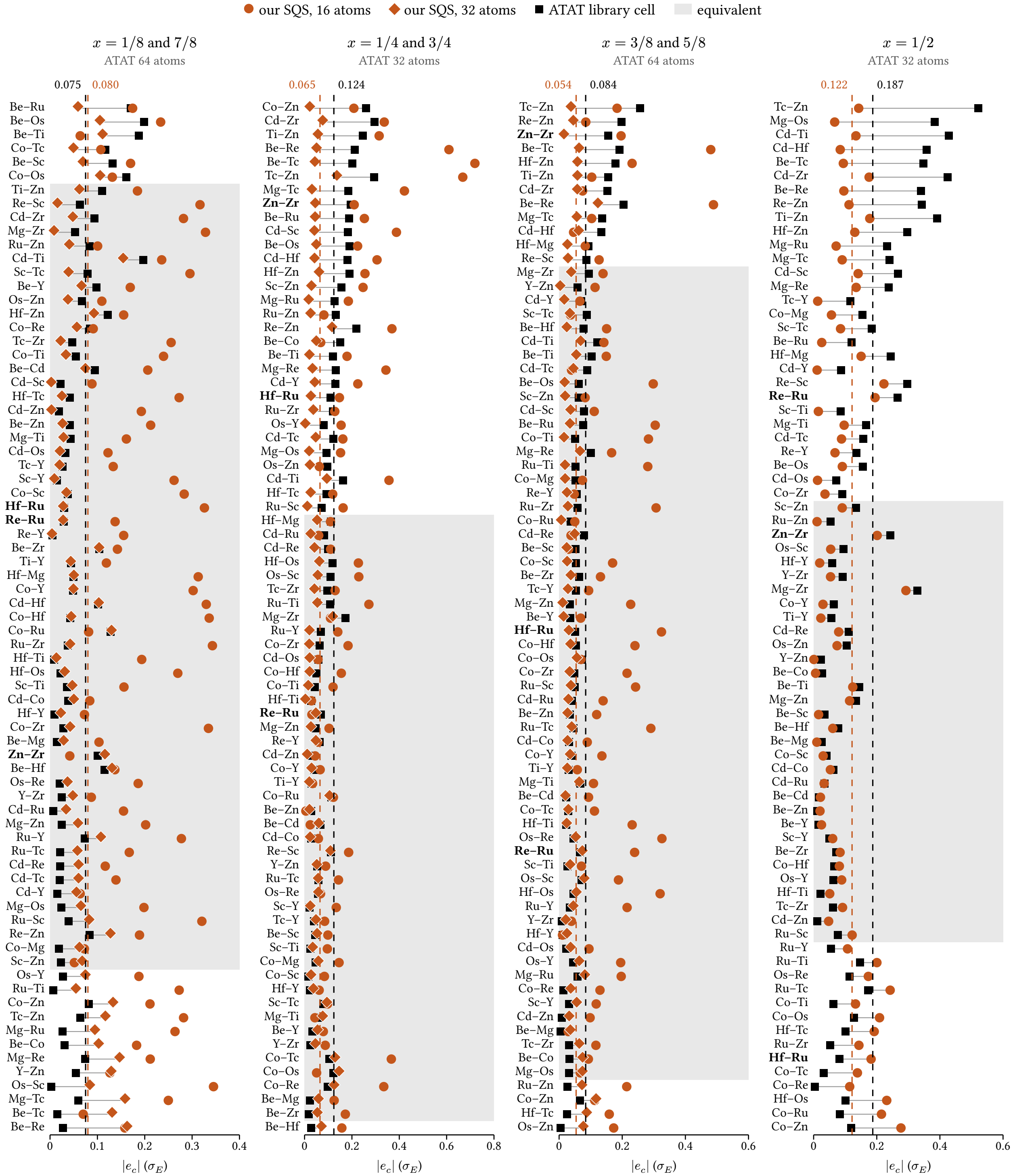

FIG. 9. As Fig. 8, for the 75 HCP binaries. Away from $x = 1/2$ our SQSs of Table I have 32 atoms (diamonds), and the circles are our 16-atom SQSs of Fig. 3. At $x = 1/2$ our SQS has 16 atoms. ATAT's cells have 64 atoms at $x = 1/8$ and $3/8$ and 32 atoms at $1/4$ and $1/2$.

## L. Ternaries, quaternaries and quinaries

The FCC ternaries are the 120 combinations of three of the ten elements of the FCC binaries. The quaternaries are the 210 combinations of four, and the quinaries the 252 combinations of five, of the same ten elements. The BCC alloys are all the combinations of three, four and five of the eight elements of the BCC binaries (56, 70 and 56). On HCP we chose 84 ternaries, 126 quaternaries and 126 quinaries of the 14 elements of the binaries, so that every element appears equally often and every pair of elements appears in each family. One HCP quinary, Be–Hf–Re–Sc–Y, is left out because its eSEN energies are incomplete. The FCC training sets contain 70,538, 70,555 and 70,462 ordered cells of at most 16 atoms, and those on BCC and HCP are about as large (up to 32 atoms on HCP). The cluster expansions use 10,000 cluster functions for three species and about 12,000 for four and five, and are held to zero formation energy at each pure element. These are many functions, but each expansion is fitted to about 70,500 cells, and we use it only to decide which cells to compute. Every error we report is on eSEN energies. On equiatomic FCC cells computed after the fit, the expansion’s root-mean-square error is 0.020 to 0.026 $\sigma_E$ in the median chemistry, no larger than its root-mean-square residual on the training cells (0.026 to $0.029\sigma_E$), so the expansions do not overfit. With more than two species the random-alloy value of a correlation is the product, over the cluster’s sites, of the composition-weighted average of each site’s basis function, and at the equiatomic composition every one of them vanishes. The 400 random 20-atom cells decorate the most compact 20-atom FCC cell with four atoms of each species. In every one of the 252 quinaries we computed every assignment of the 12 cells with the smallest predicted errors, and chose among them on these energies.

The FCC training sets include 1,488 ternary, 764 quaternary and 109 quinary equiatomic configurations, and those on BCC and HCP similarly few. The FCC ternary cells of at most 12 atoms alone allow 18,210 such configurations, and each 15-atom cell more than 6,000. The FCC configurations of Sec. V come from the cells of the training set whose number of atoms is a multiple of three (42 cells of 3 to 15 atoms), of four (66 cells of 4 to 16 atoms) or of five (21 cells of 5 to 15 atoms). On each cell we kept the equiatomic configurations that are distinct by symmetry and not periodic in a smaller cell. We kept all of them on the ternary cells of up to 12 atoms and the quinary cells of up to 10 atoms, and drew 1,000 at random on each of the eleven 15-atom cells. On the quaternary cells we kept all of them up to 6,000 per cell, and drew 1,000 at random on the larger ones. This gives 29,210 ternary, 52,508 quaternary and 53,948 quinary configurations. In the same way we generated 28,419, 49,474 and 51,960 on BCC (without its four most elongated training cells) and 51,979, 90,217 and 33,472 on HCP.

A configuration with its species assigned another way is another structure. On the cells where we kept every configuration it is another candidate, and on the larger cells it is almost always new. We predicted the error of every such structure with the cluster expansion. We then computed, as for the training set, the energies of every assignment of each candidate whose predicted error was within $0.03\sigma_E$ of the best ($0.05\sigma_E$ for the ternaries and the FCC quaternaries), in sample or for any chemistry left out. This is between 23 and 89 candidates for each lattice and number of species. For the FCC quinaries 188 candidates are that close, and we computed the best 40. The SQS is chosen on these eSEN energies. Choosing on the energies predicted by the cluster expansions instead changes the held-out error by less than $0.01\sigma_E$. The best candidate left uncomputed is predicted to be worse than the chosen SQS by $0.008\sigma_E$ for the FCC quinaries and by 0.025 to $0.057\sigma_E$ for the others. An uncomputed candidate could therefore match the SQS we chose, but is unlikely to be better by more than the resolution. We also computed every structure of each SSOS.

## M. Assigning the species

In order of Mendeleev number [41], our 29 elements and their numbers are Sc 19, Y 25, Zr 49, Hf 50, Ti 51, Ta 52, Nb 53, V 54, W 55, Mo 56, Cr 57, Re 58, Tc 59, Ru 62, Os 63, Co 64, Rh 65, Ir 66, Ni 67, Pt 68, Pd 69,

Au 70, Ag 71, Cu 72, Mg 73, Cd 75, Zn 76, Be 77 and Al 80. The first element of an alloy in this list is A, the second B, and so on, in the SQS and in every structure of an SSOS. The structure files in the Supplemental Material come with the same numbers for 103 elements.

A cell that is its own exchange would make the rule unnecessary. Our FCC ternary SQS is one, so all six assignments of its species give the same structure. No five-species crystal can be, because the permutations of the species produced by the symmetries of a crystal form a solvable group and the group of all 120 permutations is not solvable.

Without a rule, the error to expect is the root mean square over the assignments. For four and five species on FCC, BCC and HCP it is 0.11, 0.070 and 0.17, and 0.12, 0.10 and $0.20\sigma_E$, compared with 0.070, 0.058 and 0.11, and 0.10, 0.044 and $0.10\sigma_E$ with the rule. For three species the two are equivalent. These errors hold out the choice of the assignment, with the cell kept fixed. When every alloy that contains one element is left out, instead of one alloy, the errors with the rule are 0.072, 0.061 and 0.12, and 0.11, 0.074 and $0.12\sigma_E$.

We chose the Mendeleev number from six ways of ordering the elements, on these same alloys. For four and five species none of the other five (atomic number, electronegativity, metallic radius, column of the periodic table and alphabetical order) is better by more than the resolution. Of 1,000 random orders of the elements, about 5% or fewer do as well, with two exceptions. In the BCC quinaries with every alloy of one element left out a third of them do. In the FCC quinaries, which include Co, 20 to 72% do, depending on what is held out. With alloys held out, the Mendeleev order gives the largest error of the six there, but it is within the resolution of the best (electronegativity order, 0.076 compared with $0.10\sigma_E$). The error with the rule for the FCC quinaries also depends on which of several equally good cells we take. Our SQS and the next candidate have the same error over every assignment ($0.122\sigma_E$), but with the rule and alloys held out their errors are 0.10 and $0.082\sigma_E$. In the second cell the Mendeleev order is within $0.003\sigma_E$ of the best of the six, and only 2% of random orders do as well.

## N. Structures shared among compositions

For the 120 FCC ternaries we consider four compositions: 1:1:1 and the three compositions 2:1:1. A common pool of 12 structures containing up to 12 atoms, with weights optimized separately for each composition, reduces the energy error to a little less than half of that of the best single structure at each composition (0.054 against $0.112\sigma_E$), at 2.4 times the computational cost. A separate SSOS at each composition, with nine structures in all, is equivalent ($0.062\sigma_E$) at 2.6 times the cost, so for four compositions sharing the structures saves nothing. With structures of at most 8 atoms the best pool, of nine structures, has an error of $0.093\sigma_E$ and is equivalent to one SQS at each composition, at 0.7 times the cost. With seven compositions, a pool of 12 structures of up to 12 atoms has an error of $0.091\sigma_E$, against 0.105 for one SQS at each composition, at 1.4 times the cost, so the two are equivalent. With structures of up to 8 atoms the pool is worse than one SQS at each.

## O. Other properties

Every property of Sec. VI was computed with eSEN, with each cell scaled to the Vegard lattice parameter of its composition. The volume and bulk modulus come from the energies at seven isotropic scales of each cell (the bulk modulus from a parabola in the volume), and are quoted relative to the linear mix of the pure elements, in units of their spread over the training set. The local distortions are relaxations of the atomic positions at fixed cell, and of positions and cell together, to forces below 0.01 eV/Å. The elastic constants come from the stresses under the six strains of $\pm 0.5\%$, with the positions relaxed at each. For the vacancies we emptied every site in turn and relaxed the positions; the reference energy of each species is that of its pure FCC crystal.

The random cells have the 128-atom shape of Sec. III (the primitive cell of a body-centered cubic superlattice with cube edge $4a$), with twelve arrangements per composition, the same twelve for every chemistry. All twelve serve every property at $x = 1/2$. At the other compositions all twelve serve the volume and the distortions, and three of them the elastic constants and vacancies. In every cell used for the vacancies, every site was emptied. The band of Fig. 5 comes from all 40 distinct arrangements of the cubic 16-atom cell (edge $2a$) at $x = 1/2$, each weighted by how often it occurs.

A composition is left out of the distortions, elastic constants and vacancies when any of its random cells, of 16 or 128 atoms or of the larger cells of the size test, rearranges at fixed cell (an atom moves by more than 0.4 of the nearest-neighbor distance). It is also left out of the vacancies when a vacancy in any of its random cells has a negative formation energy or its relaxation does not converge, and out of the elastic constants when one of its random cells is elastically unstable. At $x = 1/2$ the random cells rearrange in six alloys (Al–Au, Al–Co, Al–Ir, Al–Pd, Al–Pt and Al–Rh). The vacancy energies also leave out Ag–Co, Ag–Ir, Ag–Ni, Ag–Rh, Al–Ni, Au–Co, Au–Ir and Au–Ni, and the elastic constants leave out Ag–Co and Ag–Al. With the two alloys left out of Sec. IV, this leaves 37 of the 45 alloys for the distortions, 35 for the elastic constants, 29 for the vacancy energies and 43 for the volume and bulk modulus.

The test of cell size used Ag–Au, Au–Pt, Ag–Ni, Al–Cu and Al–Ni, and the cubic random cells of Sec. III (32 to 1,024 atoms), plus simple cubic cells with edge $8a$ (2,048 atoms, six arrangements per composition), with the positions relaxed at fixed cell. Thirteen compositions remain after the rule above. We fit $b + c/L$ to the mean relaxation energy and the mean square displacement at each size from 256 atoms up and take $b$ as the limit. Its standard error is 2% for the RMS displacement and 3% for the relaxation energy in the median composition. In the median composition the relaxation energy of the random 128-atom cells is already within 5% of its limit.

## P. Cost of an SSOS

We estimated the cost of a calculation in a plane-wave code as the number of irreducible k-points times $N^2$, for a cell of $N$ atoms. Below a few hundred atoms the fast Fourier transforms dominate, and the work for each k-point grows as $N^2$. The orthogonalization of the bands, which grows as $N^3$, dominates only in larger cells. We used a $\Gamma$-centred mesh of fixed density (a spacing of $0.2 Å^{-1}$ at $a = 4$ Å) on each cell's reduced basis, reduced by the point group of the decorated cell and by time reversal, and assumed the same number of relaxation steps for every cell. At fixed density the number of k-points falls as $1/N$, so the cost of a cell grows as $N$ rather than $N^2$. The SSOS literature compares the cost of an SSOS with that of an SQS through the $N^3$ scaling of DFT [13, 17–19], which holds only in cells much larger than these. We count the k-points as well, because the cells being compared differ in size. An SSOS of five structures from the training set costs 4.2 times one SQS for the FCC binaries, 5.6 times for the FCC ternaries, 6.2 times for the quaternaries and 5.3 times for the quinaries. ATAT's 36-atom ternary cell costs 3.2 times our 12-atom SQS, and a random 20-atom quinary cell 1.8 times our 15-atom SQS.

The quinary sets that Jiang and Uberuaga published [13] cost less than one SQS, 0.73 times as much on FCC and 0.68 times on BCC. We computed their energies for every assignment of the species, in the same alloys as for our quinary SQSs. Over all assignments the errors of the Jiang–Uberuaga SSOSs are $0.080\sigma_E$ on FCC and $0.042\sigma_E$ on BCC, and with our assignment rule 0.068 and $0.024\sigma_E$. Our SQSs, with the rule, have errors of 0.10 and $0.044\sigma_E$. On BCC the two are equivalent. On FCC the Jiang–Uberuaga SSOS is more accurate by $0.034\sigma_E$, about the resolution, and is equivalent to our next candidate SQS ($0.082\sigma_E$).

## Q. Checks of the SSOS calculation

We checked the SSOS calculation in three ways. First, we reproduced the two sets that Jiang and Uberuaga published for equiatomic BCC and FCC quinaries [13]. Our correlations equal the 90 values they list for each lattice to the five printed decimals, and fitting the weights to their objective returns their structures and their weights. Second, for an FCC binary SSOS of five chosen at $x = 1/2$ on GRACE-2L energies and three chemistries (Al–Ni, Ag–Au and Ag–Ni), we recomputed every correlation of each structure directly from its atomic positions, and its energy from the cluster expansion. Both agree with the values used in the screening to the printed digits, and the weighted GRACE-2L energies of the five structures agree with their weighted cluster-expansion energies to within 0.2 meV/atom. Third, we compared the weights from the iterative solver with those of an exact solver of the constrained least-squares problem. The error changes by less than $2 \times 10^{-4}\sigma_E$. The sets in Fig. 4 use the exact weights. The SSOSs are found by an exhaustive search over all pairs of candidates, then by adding single structures and exchanging members of the set as long as the error decreases.

The SSOS chosen without energies (Sec. V) has five structures from the training set, chosen and weighted to match the correlations of the random alloy over ten pair and four triplet shells. It is equivalent to one SQS on FCC and BCC.